\documentclass[twocolumn,aps,prb,10pt,superscriptaddress,longbibliography,floatfix]{revtex4-2}

\usepackage{amsmath}
\usepackage{bm}
\usepackage{glossaries}
\usepackage{booktabs}
\usepackage{graphicx}
\usepackage{mathtools}
\usepackage{multirow}
\usepackage{textcomp}
\usepackage[dvipsnames,svgnames]{xcolor}
\usepackage[english]{babel}
\usepackage{xurl}
\usepackage{xparse}
\usepackage{xr}
\usepackage[destlabel]{hyperref}
\IfFileExists{supp.aux}{\externaldocument[SI-]{supp}}{}

\ifdefined\XeTeXversion\AtBeginDvi{}\fi

\NewDocumentCommand{\suppfig}{m !g}{%
    \href{supp.pdf\#fig:#1}{%
        \ifcsname r@SI-fig:#1\endcsname
            \ref*{SI-fig:#1}%
        \else
            \IfNoValueTF{#2}{\ref*{SI-fig:#1}}{S#2}%
        \fi
    }%
}

\usepackage{orcidlink}
\hypersetup{
  pdfnewwindow=true,
  colorlinks=true,
  linkcolor=Blue,
  citecolor=Blue,
  filecolor=Blue,
  urlcolor=Blue
}

\addto\extrasenglish{%
}

\newacronym{md}{MD}{molecular dynamics}
\newacronym{dft}{DFT}{density functional theory}
\newacronym{mlp}{MLP}{machine learning potential}
\newacronym{fmkd}{FMKD}{foundation-model knowledge distillation}
\newacronym{nep}{NEP}{neuroevolution potential}
\newacronym{nemd}{NEMD}{nonequilibrium molecular dynamics}
\newacronym{ace}{ACE}{atomic cluster expansion}
\newacronym{cnt}{CNT}{carbon nanotube}
\newacronym{mae}{MAE}{mean absolute error}
\newacronym{eam}{EAM}{embedded-atom method}
\newacronym{rmse}{RMSE}{root-mean-square error}
\newacronym{dmm}{DMM}{diffuse mismatch model}

\usepackage{siunitx}
\DeclareSIUnit\angstrom{\text{\AA}}
\DeclareSIUnit\atom{\text{atom}}

\newcommand{\GPUMD}{GPUMD}

\makeatletter
\newcommand{\resultheading}[1]{\begingroup\interlinepenalty=10000\noindent\textbf{#1}\par\endgroup\nobreak\@afterheading}
\makeatother
\newcommand{\backmatterheading}[1]{\par\addvspace{0.5cm}\noindent\textbf{\large #1}\par\nobreak}

\begin{document}
\hyphenation{RMSE RMSEs}

\title{Foundation-model knowledge distillation for high-throughput molecular dynamics across materials and interfaces}

\author{Feiyu Zhou}
\thanks{These authors contributed equally to this work.}
\affiliation{Laboratory for Multiscale Mechanics and Medical Science, SV LAB, School of Aerospace, Xi'an Jiaotong University, Xi'an 710049, China}

\author{Wei Qiu}
\thanks{These authors contributed equally to this work.}
\affiliation{School of Chemistry, Tel Aviv University, Tel Aviv 6997801, Israel}

\author{Zihan Yan}
\affiliation{School of Engineering, Westlake University, Hangzhou 310030, China}

\author{Zhiqiang Zhao}
\affiliation{Department of Mechanical Science and Bioengineering, Graduate School of Engineering Science, The University of Osaka, Osaka 560-8531, Japan}

\author{Wenwu Jiang}
\affiliation{Department of Modern Mechanics, University of Science and Technology of China, Hefei 230026, China}

\author{Denan Li}
\affiliation{Department of Physics, School of Science, Westlake University, Hangzhou 310030, China}

\author{Yu Bao}
\affiliation{Institute of Advanced Materials (Shenzhen) Co., Ltd., China Iron \& Steel Research Institute Group, Shenzhen 518045, China}

\author{Xinyu Zhang}
\affiliation{College of Computer Science and Artificial Intelligence, Fudan University, Shanghai 200433, China}

\author{Jiaduo Guo}
\affiliation{Laboratory for Multiscale Mechanics and Medical Science, SV LAB, School of Aerospace, Xi'an Jiaotong University, Xi'an 710049, China}

\author{Yi Hu}
\affiliation{Zhongguancun Institute of Artificial Intelligence, Beijing 100094, China}

\author{Hekai Bu}
\affiliation{College of Physical Science and Technology, Bohai University, Jinzhou 121013, China}
\affiliation{Wisevolve, Jinzhou 121013, China}

\author{Bowen Zhang}
\affiliation{State Key Laboratory of Advanced Composites and Structures for Extreme Environments, Harbin Institute of Technology, Harbin 150080, China}

\author{Fengzijun Pan}
\affiliation{School of Transportation Science and Engineering, Harbin Institute of Technology, Harbin 150090, China}

\author{Zhoulin Liu}
\affiliation{School of Science, Harbin Institute of Technology, Shenzhen 518055, China}

\author{Fengnian Zhuang}
\affiliation{State Key Laboratory for Strength and Vibration of Mechanical Structures, Shaanxi Engineering Laboratory for Vibration Control of Aerospace Structures, School of Aerospace, Xi'an Jiaotong University, Xi'an 710049, China}

\author{Shilin Deng}
\affiliation{Department of Engineering Mechanics, School of Civil Engineering, Wuhan University, Wuhan 430072, China}

\author{Pingyang Zhang}
\affiliation{National Engineering Laboratory for Reducing Emissions from Coal Combustion, Shandong Key Laboratory of Green Thermal Power and Carbon Reduction, Shandong University, Jinan 250061, China}

\author{Xujiang Wang}
\affiliation{National Engineering Laboratory for Reducing Emissions from Coal Combustion, Shandong Key Laboratory of Green Thermal Power and Carbon Reduction, Shandong University, Jinan 250061, China}

\author{Ziliang Wang}
\affiliation{National Engineering Laboratory for Reducing Emissions from Coal Combustion, Shandong Key Laboratory of Green Thermal Power and Carbon Reduction, Shandong University, Jinan 250061, China}

\author{Zhongke Qu}
\affiliation{School of Human Settlements and Civil Engineering, Xi'an Jiaotong University, Xi'an 710049, China}

\author{Ke Zhou}
\affiliation{College of Energy, SIEMIS, Soochow University, Suzhou 215006, China}
\affiliation{Jiangsu Key Laboratory of Power Batteries for Manned Aviation, Suzhou 215000, China}

\author{Zepeng Fan}
\affiliation{School of Transportation Science and Engineering, Harbin Institute of Technology, Harbin 150090, China}

\author{Yuanpeng Liu}
\affiliation{State Key Laboratory of Advanced Composites and Structures for Extreme Environments, Harbin Institute of Technology, Harbin 150080, China}

\author{Wenshan Yu}
\affiliation{State Key Laboratory for Strength and Vibration of Mechanical Structures, Shaanxi Engineering Laboratory for Vibration Control of Aerospace Structures, School of Aerospace, Xi'an Jiaotong University, Xi'an 710049, China}

\author{Yan Chen}
\affiliation{Laboratory for Multiscale Mechanics and Medical Science, SV LAB, School of Aerospace, Xi'an Jiaotong University, Xi'an 710049, China}

\author{Fei Shuang}
\affiliation{State Key Laboratory of Nonlinear Mechanics, Institute of Mechanics, Chinese Academy of Sciences, Beijing 100190, China}

\author{Jiahui Liu}
\affiliation{Zhongguancun Institute of Artificial Intelligence, Beijing 100094, China}

\author{Shi Liu}
\affiliation{Department of Physics, School of Science, Westlake University, Hangzhou 310030, China}
\affiliation{Institute of Natural Sciences, Westlake Institute for Advanced Study, Hangzhou 310024, China}

\author{Yizhou Zhu}
\affiliation{School of Engineering, Westlake University, Hangzhou 310030, China}

\author{Wengen Ouyang}
\affiliation{Department of Engineering Mechanics, School of Civil Engineering, Wuhan University, Wuhan 430072, China}
\affiliation{State Key Laboratory of Water Resources Engineering and Management, Wuhan University, Wuhan 430072, China}

\author{Shigenobu Ogata}
\affiliation{Department of Mechanical Science and Bioengineering, Graduate School of Engineering Science, The University of Osaka, Osaka 560-8531, Japan}

\author{Yong Ni}
\affiliation{Department of Modern Mechanics, University of Science and Technology of China, Hefei 230026, China}

\author{Zheyong Fan}
\email{brucenju@gmail.com}
\affiliation{College of Physical Science and Technology, Bohai University, Jinzhou 121013, China}
\affiliation{Wisevolve, Jinzhou 121013, China}

\author{Yilun Liu}
\email{yilunliu@mail.xjtu.edu.cn}
\affiliation{Laboratory for Multiscale Mechanics and Medical Science, SV LAB, School of Aerospace, Xi'an Jiaotong University, Xi'an 710049, China}

\author{Shengying Yue}
\email{syyue@xjtu.edu.cn}
\affiliation{Laboratory for Multiscale Mechanics and Medical Science, SV LAB, School of Aerospace, Xi'an Jiaotong University, Xi'an 710049, China}

\author{Penghua Ying}
\email{penghua@xjtu.edu.cn}
\affiliation{Laboratory for Multiscale Mechanics and Medical Science, SV LAB, School of Aerospace, Xi'an Jiaotong University, Xi'an 710049, China}

\begin{abstract}
\vspace{0.5cm}
\noindent\textbf{Abstract}
High-throughput materials discovery has largely focused on static properties, as screening dynamical properties requires accurate interatomic potentials and extensive molecular dynamics simulations. Here we present foundation-model knowledge distillation (FMKD), which trains compact, task-specific potentials on predictions from pretrained atomistic foundation models without additional density functional theory calculations. The distilled potentials achieve peak molecular dynamics throughputs two to five orders of magnitude higher than those of the benchmarked foundation models while capturing plastic deformation, thermal transport, ionic diffusion and chemical reactions. Comparisons across teachers reveal that even high-fidelity distillation can preserve systematic biases in water diffusivity and phase transition temperatures. Using FMKD, we screen 45 metal--diamond interfaces through nonequilibrium simulations and identify a thermal conductance scaling relation combining bulk vibrational properties with interfacial shear stiffness. Thus, FMKD extends high-throughput materials discovery to properties governed by collective atomic dynamics at finite temperatures and under nonequilibrium conditions.

\vspace{2.25cm}
\end{abstract}

\maketitle

\noindent\textbf{INTRODUCTION}
\vspace{0.2cm}

\noindent High-throughput computation has accelerated the search for new inorganic materials by screening candidates for static and equilibrium properties such as formation energies and phase stability~\cite{Curtarolo2013HighThroughput,Merchant2023Scaling}. However, material performance under service conditions often depends on dynamical processes such as plastic deformation, phase transformations, ion migration, heat transport and interfacial reactions. Extending high-throughput screening to these dynamical properties requires accurate and computationally efficient \gls{md} simulations.

Two computational bottlenecks limit high-throughput \gls{md}. \Glspl{mlp} enable large-scale simulations by learning potential-energy surfaces from quantum-mechanical reference data~\cite{Behler2007Generalized}. However, constructing accurate potentials typically requires extensive \gls{dft} calculations. Building the unified neuroevolution potential UNEP-v1 for 16 elemental metals and their alloys, for example, required over \(10^5\) \gls{dft}-labeled configurations and roughly six million CPU-hours~\cite{song2024-NEP16}. State-of-the-art atomistic foundation models such as MACE~\cite{batatia2025macemh1}, EquiformerV3 (EqV3)~\cite{liao2026equiformerv3} and UMA~\cite{Wood2025UMA} reduce the need for system-specific \gls{dft} labeling through pretraining on large, chemically diverse datasets such as MPtrj~\cite{deng2023chgnet} and OMat24~\cite{barrosluque2026omat24}, but their computational cost and memory requirements remain substantial for long, large-scale \gls{md} simulations.

Knowledge distillation offers a route to overcoming both bottlenecks by transferring predictions from a high-capacity teacher model to a compact student model. Building on prior work on indirect learning of interatomic potentials~\cite{Morrow2022IndirectLearning}, recent studies have combined foundation-model distillation with fine-tuning and active learning~\cite{Wang2025PFD,Lian2026ActiveLearningDistillation}, enabling large-scale simulations across condensed-phase and interfacial systems~\cite{WangCheng2026LatentElectrostatics,Zhou2026SemiconductorDistillation}. LightPFP further demonstrated that fine-tuning with a small number of higher-level \gls{dft} calculations can correct systematic errors inherited from the teacher~\cite{Li2025LightPFP}.

A central challenge is distinguishing distillation fidelity from physical accuracy. Even a student that faithfully reproduces its teacher's energies and forces may inherit systematic biases that compromise dynamical predictions~\cite{Li2025LightPFP,Morrow2023Validation}. In the absence of additional \gls{dft} labeling, the choice of teacher therefore becomes particularly important. However, how strongly dynamical predictions depend on the teacher and how this dependence varies across materials and physical processes remain unclear. More broadly, it remains to be established whether distilled potentials can support reliable high-throughput screening of dynamical properties and reveal the underlying physical principles across chemically diverse systems.

\begin{figure*}[t]
    \centering
    \makebox[\textwidth][c]{\includegraphics[width=179mm]{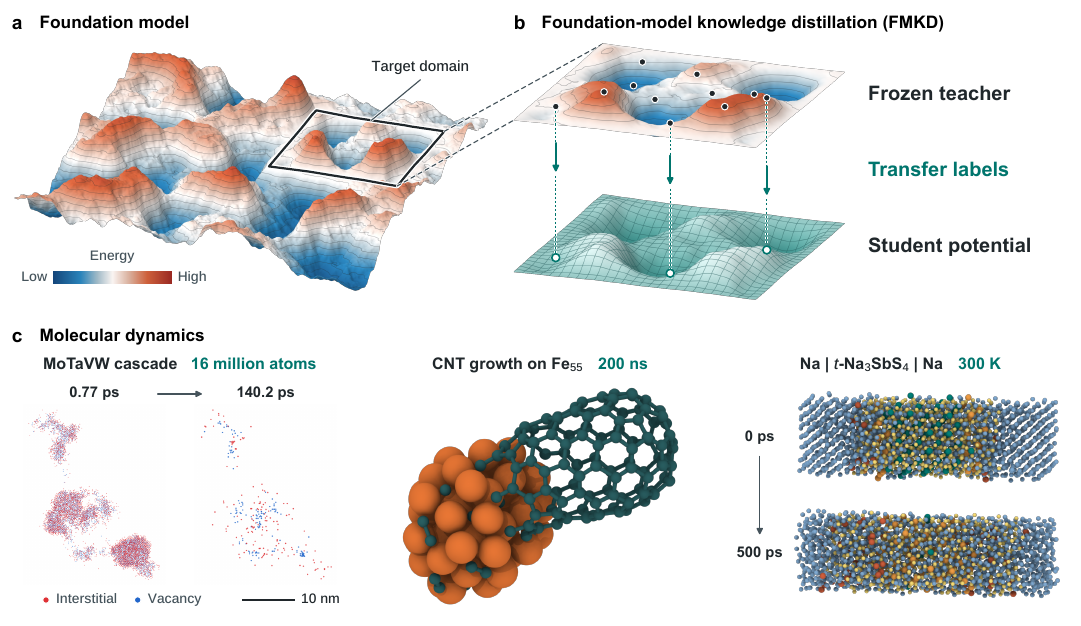}}
    \caption{\textbf{Foundation-model knowledge distillation for large-scale molecular dynamics.}
    \textbf{a,} Target configurational domain on the foundation model's potential-energy surface.
    \textbf{b,} A compact student learns energies, forces and virials from a frozen teacher without additional \gls{dft} calculations.
    \textbf{c,} \gls{fmkd}-\gls{nep} simulations. Left, a 100\,keV cascade in 16-million-atom MoTaVW~\cite{song2024-NEP16}. Middle, \gls{cnt} growth on $\mathrm{Fe_{55}}$~\cite{Hedman2024CNT} (teal C and orange Fe). Right, the $\mathrm{Na}\,|\,t\text{-}\mathrm{Na_3SbS_4}\,|\,\mathrm{Na}$ interface~\cite{Liu2026FIRE} at 0 and 500\,ps (300\,K). Loss of Sb--S coordination indicates electrolyte decomposition~\cite{Wu2018NaInterphase}. Na is blue-gray and S is yellow. Sb colors indicate the number of S neighbors within 2.85\,\AA{} (teal $\geq 4$, orange 2--3, red 0--1).}
    \label{fig:fmkd-workflow}
\end{figure*}

Here we present a unified \gls{fmkd} framework for high-throughput \gls{md} across materials and interfaces (\autoref{fig:fmkd-workflow}a,b). Without additional \gls{dft} training labels, we construct compact \glspl{nep}~\cite{Fan2021NEP} that enable simulations of multimillion-atom irradiation cascades, plastic deformation, anharmonic heat transport, ionic diffusion, \gls{cnt} growth over 200\,ns and chemical reactions at sodium metal--solid electrolyte interfaces (\autoref{fig:fmkd-workflow}c). Systematic comparisons across teachers reveal how inherited biases influence dynamical predictions and provide practical guidance for teacher selection. We further distill 15 metal--carbon potentials and screen 45 metal--diamond interfaces using large-scale \gls{nemd} simulations, revealing a scaling relation that combines bulk vibrational properties with interfacial shear stiffness to predict interfacial lattice thermal conductance.

\vspace{0.5cm}

\noindent\textbf{RESULTS}

\vspace{0.2cm}
\resultheading{Foundation-model knowledge distillation for efficient molecular dynamics}

\noindent \gls{fmkd} transfers the chemical knowledge of a pretrained foundation model into a compact potential tailored to a target material system (\autoref{fig:fmkd-workflow}a,b). To train each student without additional \gls{dft} calculations, we use the frozen teacher to label representative configurations drawn from existing datasets or generated through active sampling. Owing to its compact functional form and efficient GPU implementation, we adopt \gls{nep}~\cite{Fan2021NEP,liang2026nep89} as our primary student architecture and denote the resulting potentials as \gls{fmkd}-\gls{nep}@Teacher.

To quantify the reduction in data-generation cost, we first consider the UNEP-v1 dataset comprising 105,464 configurations across 16 elemental metals and their alloys~\cite{song2024-NEP16}. Generating the original \gls{dft} reference labels required an estimated \(6\times10^6\) CPU-hours~\cite{song2024-NEP16}, whereas relabeling the entire dataset with frozen EqV3-MPtrj took only 3.0\,h on a single NVIDIA RTX PRO 6000 GPU (\autoref{fig:performance-metals}a). As shown below, the distilled potential closely reproduces the predictions of the original \gls{dft}-trained UNEP-v1 in large-scale \gls{md} simulations of alloys.

We next compare the simulation speed and memory scaling of distilled \gls{nep}, \gls{ace}~\cite{Drautz2019ACE} and DPA4C~\cite{Li2026DPA4C} potentials against foundation models on periodic fcc Cu supercells using a single NVIDIA RTX 4090D GPU (\autoref{fig:performance-metals}b). Among the distilled students, \gls{fmkd}-\gls{nep} reaches the highest peak speed of \(6.69\times10^7\) atom-steps per second, matching the universal potential NEP89~\cite{liang2026nep89} and exceeding the benchmarked foundation models by two to five orders of magnitude. At 864 atoms, \gls{fmkd}-\gls{nep} is \(1.2\times10^4\) times as fast as EqV3-OMat24. It retains 94\% of its peak throughput at over one million atoms, whereas several foundation models exhaust GPU memory at just 2,048 atoms. \gls{fmkd}-\gls{nep} enables million-atom, hundred-nanosecond and reactive simulations on a single GPU (\autoref{fig:fmkd-workflow}c).

\begin{figure*}[tp]
    \centering
    \makebox[\textwidth][c]{\includegraphics[width=174mm]{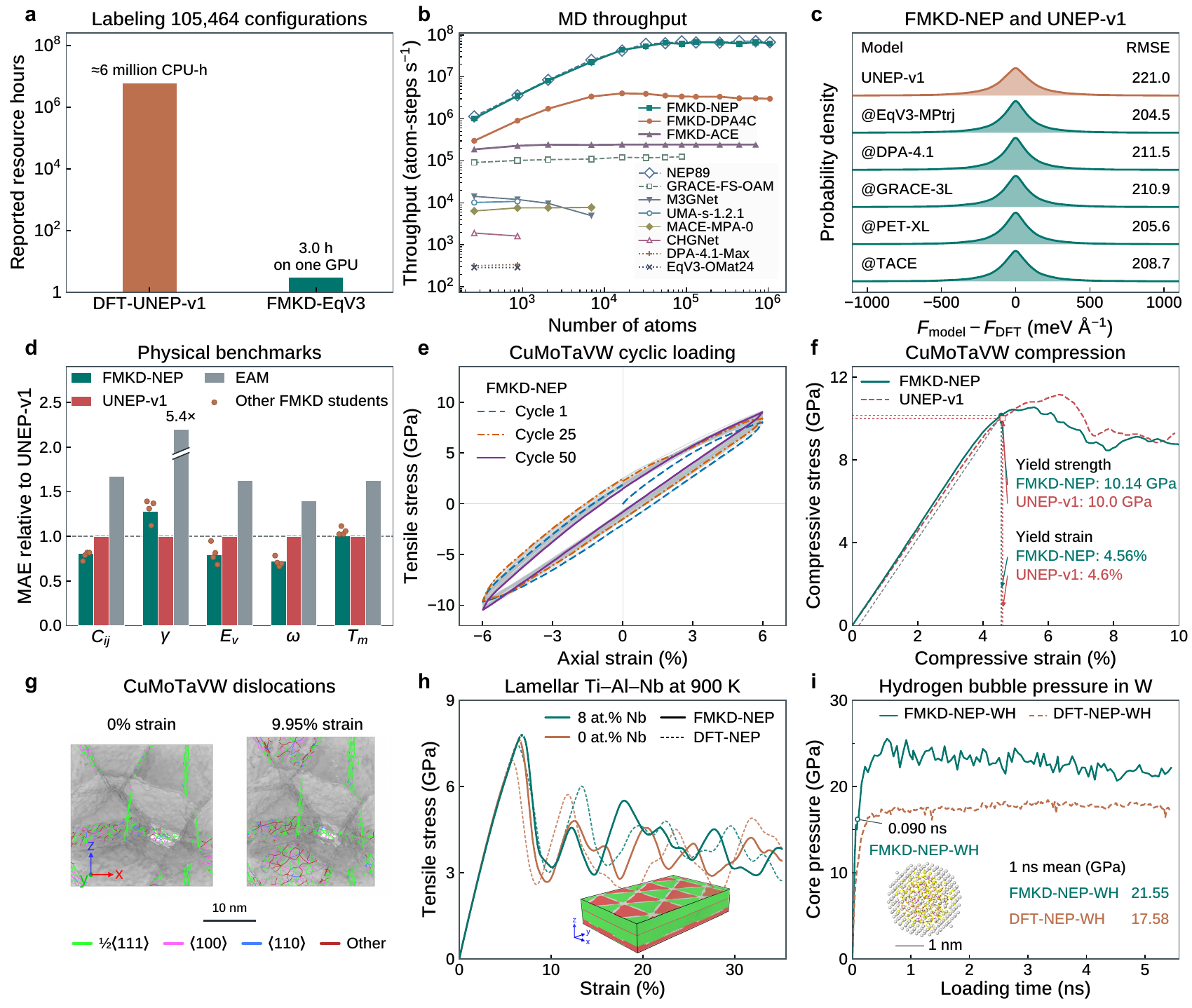}}
    \caption{\textbf{Computational efficiency, accuracy and large-scale dynamics in metals and alloys.}
    \textbf{a,} Labeling costs for 105,464 UNEP-v1 configurations using \gls{dft}~\cite{song2024-NEP16} versus frozen EqV3-MPtrj on one NVIDIA RTX PRO 6000 GPU.
    \textbf{b,} Microcanonical (NVE) \gls{md} throughput for fcc Cu on one NVIDIA RTX 4090D GPU.
    \textbf{c,} Probability densities of force-component errors across three external alloy datasets~\cite{song2024-NEP16}. TACE denotes TECE-OAM-RRA-1.0.
    \textbf{d,} Mean absolute errors (MAEs) in elastic constants ($C_{ij}$), surface energies ($\gamma$), vacancy formation energies ($E_v$), phonon frequencies ($\omega$) and melting temperatures ($T_{m}$) across 16 metals, normalized by the corresponding UNEP-v1 MAEs~\cite{song2024-NEP16} (\href{supp.pdf\#note:foundation-model-selection}{Supplementary Note~1}). Teal bars represent \gls{fmkd}-\gls{nep}@EqV3-MPtrj.
    \textbf{e,} Polycrystalline CuMoTaVW hysteresis over 50 tension--compression cycles ($\pm 6\%$ strain)~\cite{Ying2025NEPReview}.
    \textbf{f,} Uniaxial compression of a 1.22-million-atom CuMoTaVW polycrystal~\cite{Ying2025NEPReview}.
    \textbf{g,} Dislocation networks in the \gls{fmkd}-\gls{nep} simulation in \textbf{f}, colored by Burgers vector.
    \textbf{h,} Individual tensile stress--strain curves for lamellar $\gamma\text{-TiAl}/\alpha_2\text{-Ti}_3\text{Al}$ from FMKD-NEP and \gls{dft}-trained \gls{nep}-TiAlNb~\cite{Zhao2024TiAlNbNEP} (inset, simulation cell).
    \textbf{i,} Bubble core pressure during $\mathrm{H_2}$ loading into a 1\,nm-radius W nanovoid at 600\,K versus \gls{dft}-trained \gls{nep}-WH~\cite{Bao2026Tungsten} (inset, snapshot at 0.09\,ns).}
    \label{fig:performance-metals}
\end{figure*}

\vspace{0.2cm}
\resultheading{Large-scale simulations of plasticity and defect dynamics in metals and alloys}

\noindent A central question is whether the computational gains of FMKD come at the cost of predictive accuracy. Guided by Matbench Discovery~\cite{riebesell2025matbench}, we selected six teachers from five model families available by 1~November~2026 (EqV3-MPtrj, EqV3-OMat24~\cite{liao2026equiformerv3}, DPA-4.1~\cite{li2026dpa4}, GRACE-3L~\cite{lysogorskiy2026grace}, PET-XL~\cite{bigi2026pet} and the TECE-OAM-RRA-1.0 variant of TACE~\cite{xu2026tace,xu2026tece}). After excluding single- and two-atom configurations and removing duplicates from the UNEP-v1 dataset~\cite{song2024-NEP16}, we retained 99,552 distinct configurations. We trained six \gls{nep} students on these configurations, each with labels from a different teacher. Across three external alloy datasets (\href{supp.pdf\#note:foundation-model-selection}{Supplementary Note~1}), five of the six students achieve force \glspl{rmse} of 204.5--211.5\,meV\,\AA$^{-1}$ against \gls{dft}, slightly below the 221.0\,meV\,\AA$^{-1}$ of \gls{dft}-trained UNEP-v1 (\autoref{fig:performance-metals}c). These five students also achieve accuracy comparable to UNEP-v1 for elastic constants, surface energies, vacancy formation energies and phonon frequencies across 16 elemental metals (\autoref{fig:performance-metals}d). Melting provides a more stringent test of phase stability. In solid--liquid coexistence simulations, their melting temperature \glspl{mae} relative to experiment range from 191 to 211\,K, compared with 189\,K for UNEP-v1 and 308\,K for the \gls{eam}.

The contrast between the two EqV3 students highlights the importance of teacher training history. The EqV3-OMat24 student exhibits larger force errors than its EqV3-MPtrj counterpart on the Mo--Ta--V--W and 13-element datasets and yields validated melting temperatures for only 11 of the 16 metals (\href{supp.pdf\#note:foundation-model-selection}{Supplementary Note~1}). We therefore exclude it from \autoref{fig:performance-metals}c,d for consistency. Both teachers share the same architecture and OMat24 pretraining~\cite{liao2026equiformerv3}, but only EqV3-MPtrj underwent further fine-tuning on MPtrj~\cite{deng2023chgnet} and subsampled Alexandria (sAlex)~\cite{barrosluque2026omat24}.

When no training dataset is available, potentials can be distilled from scratch by committee-guided sampling. For the five-element AlCoCrFeNi alloy, a potential trained on 1,628 EqV3-MPtrj-labeled configurations reproduces \gls{dft} defect energies and elastic moduli~\cite{Li2025LightPFP} (\href{supp.pdf\#note:foundation-model-selection}{Supplementary Note~1}).

Using \gls{fmkd}-\gls{nep}@EqV3-MPtrj, which achieves the lowest alloy force \gls{rmse} across the three external alloy datasets (\autoref{fig:performance-metals}c), we next probe collective nonequilibrium dynamics at scales beyond the practical reach of direct foundation-model \gls{md}. Over 50 tension--compression cycles ($\pm 6\%$ strain, 12\,ns), the distilled potential reproduces both the stress--strain hysteresis and cyclic hardening of polycrystalline CuMoTaVW predicted by UNEP-v1~\cite{Ying2025NEPReview} (\autoref{fig:performance-metals}e). Under uniaxial compression of a 1.22-million-atom polycrystal, it captures dislocation emission from grain boundaries and predicts a yield strength of 10.14\,GPa compared with 10.0\,GPa for UNEP-v1 (\autoref{fig:performance-metals}f,g). At an even larger scale, we simulate primary radiation damage in a 16-million-atom \mbox{MoTaVW} alloy. In a 100\,keV displacement cascade following the protocol of Song \textit{et al.}~\cite{song2024-NEP16}, the Frenkel-pair count drops by 96.9\%, from 5,124 at 0.77\,ps to 157 at 140.2\,ps (\autoref{fig:fmkd-workflow}c).

We also assess whether distilled potentials capture the effects of solutes on plasticity and defect evolution. In million-atom tensile simulations of lamellar \(\gamma\)-TiAl/\(\alpha_2\)-Ti\(_3\)Al at 900\,K, the distilled potential predicts a \(\sim12\%\) increase in mean flow stress with 8\,at.\%~Nb. This estimate, averaged over 10--35\% strain and three independent runs per composition (Supplementary Fig.~\suppfig{tialnb-tension}{18}e), agrees with the prediction of the \gls{dft}-trained NEP-TiAlNb~\cite{Zhao2024TiAlNbNEP} (\autoref{fig:performance-metals}h). In tungsten, the W--H potential distilled from EqV3-MPtrj reproduces both the rapid pressurization and subsequent saturation in a hydrogen-filled nanovoid over 5.45\,ns and the formation of planar hydrogen clusters that act as hydride precursors~\cite{Bao2026Tungsten} (\autoref{fig:performance-metals}i). Additional tests of shock propagation and surface reconstruction are presented in \href{supp.pdf\#note:surface-mechanical-benchmarks}{Supplementary Note~2}.

\begin{figure*}[tp]
    \centering
    \makebox[\textwidth][c]{\includegraphics[width=178mm]{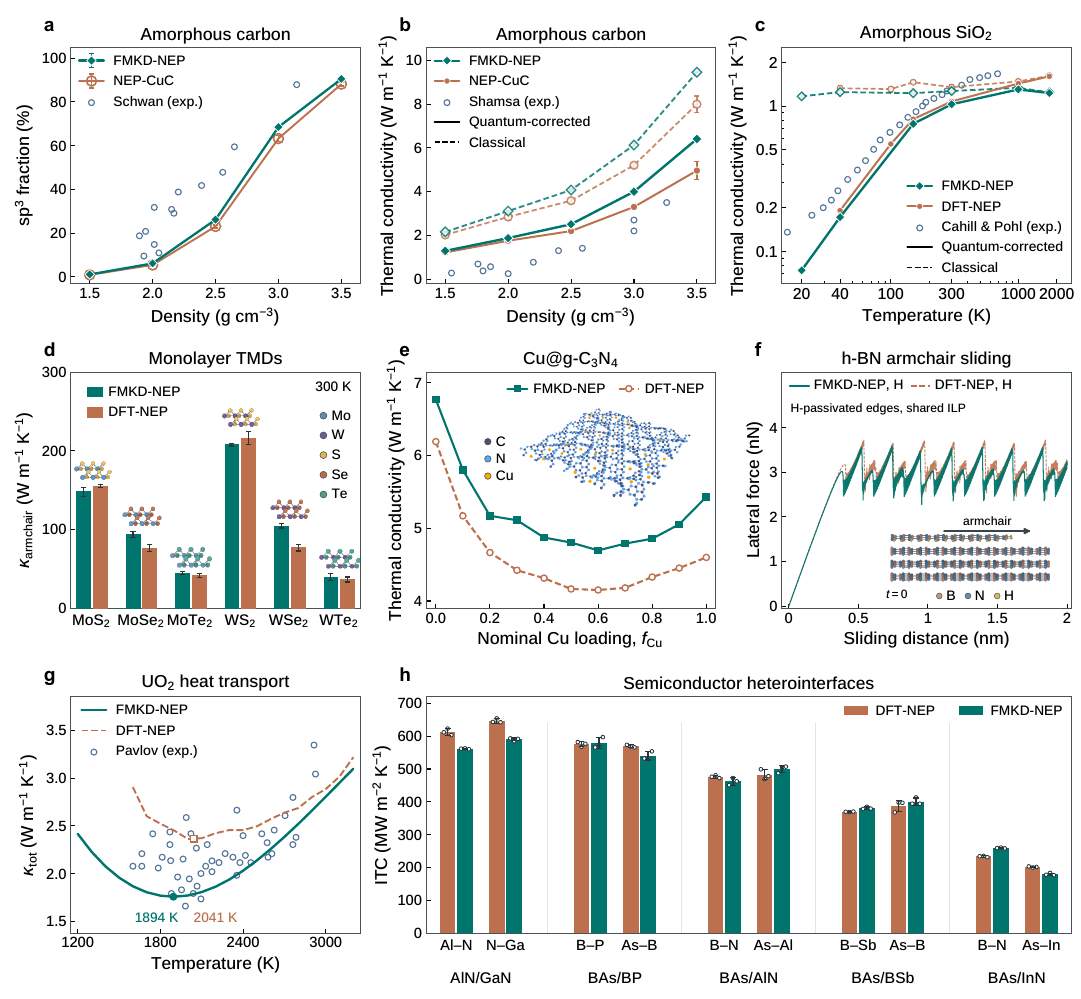}}
    \caption{\textbf{Thermal transport and sliding friction in solids and at heterointerfaces.}
    \textbf{a,b,} $sp^3$ fraction (\textbf{a}) and 300\,K thermal conductivity (\textbf{b}) versus density in amorphous carbon, compared with NEP-CuC~\cite{Zhou2026NEPCuCPreprint} and experiments~\cite{Schwan1996Carbon,Shamsa2006Carbon}.
    \textbf{c,} Thermal conductivity of amorphous SiO$_2$ from homogeneous \gls{nemd} (HNEMD), compared with \gls{dft}-\gls{nep}~\cite{liang2023mechanisms} and experiment~\cite{cahill1989heat}.
    \textbf{d,} Armchair thermal conductivity of six monolayer transition-metal dichalcogenides~\cite{Jiang2026TMDHybrid}. In \textbf{a--d}, error bars show s.e.m.
    \textbf{e,} Zigzag in-plane thermal conductivity of Cu@g-C$_3$N$_4$ at 300\,K~\cite{Jiang2026CuC3N4}.
    \textbf{f,} Armchair sliding of four-layer h-BN with H-passivated edges. Both simulations use the same interlayer potential (ILP)~\cite{Bu2026HybridVdW}.
    \textbf{g,} Total thermal conductivity of UO$_2$ versus \gls{dft}+$U$-trained \gls{nep}-UO$_2$~\cite{Zhuang2027UO2} and experiment~\cite{Pavlov2017UO2}. Labels mark the conductivity minima.
    \textbf{h,} Interfacial thermal conductance (ITC) across five semiconductor heterointerfaces with two terminations each~\cite{Hu2026SemiCID}. Bars show mean $\pm$ s.d.\ and circles show individual runs.}
    \label{fig:anharmonic}
\end{figure*}

\vspace{0.2cm}
\resultheading{Lattice dynamics and thermal transport across materials and interfaces}

\noindent We next assess the ability of distilled potentials to describe harmonic and anharmonic interactions through lattice dynamics and thermal transport (\autoref{fig:anharmonic}). In melt-quenched amorphous carbon, the distilled potential predicts that increasing the density from 1.5 to 3.5\,g\,cm$^{-3}$ raises the $sp^3$ fraction from 1.1\% to 90.5\% (\autoref{fig:anharmonic}a) and increases the 300\,K thermal conductivity four- to fivefold (\autoref{fig:anharmonic}b). These trends are consistent with predictions from the \gls{dft}-trained NEP-CuC~\cite{Zhou2026NEPCuCPreprint} and thin-film measurements~\cite{Schwan1996Carbon,Shamsa2006Carbon}, although the measured thermal conductivities are generally lower. In amorphous silica, the distilled potential yields a nearly temperature-independent classical thermal conductivity from 20 to 1,750\,K. Incorporating quantum corrections recovers the experimentally observed increase in thermal conductivity with temperature~\cite{cahill1989heat}, in agreement with \gls{dft}-\gls{nep} predictions~\cite{liang2023mechanisms} (\autoref{fig:anharmonic}c). Additional benchmarks on calcium silicate hydrates demonstrate a 40--80-fold reduction in the computational cost of elastic-tensor calculations relative to EqV3-MPtrj (\href{supp.pdf\#note:disordered-solids}{Supplementary Note~3}).

Across six monolayer $2H$ transition-metal dichalcogenides, \gls{fmkd}-\gls{nep} reproduces all nine phonon branches obtained from \gls{dft} calculations and predicts a 5.2-fold decrease in thermal conductivity from WS$_2$ to WTe$_2$ at 300\,K, compared with a 5.9-fold decrease for \gls{dft}-\gls{nep} (\autoref{fig:anharmonic}d)~\cite{Jiang2026TMDHybrid}. In Cu@g-C$_3$N$_4$, \gls{fmkd}-\gls{nep} predicts higher thermal conductivities than \gls{dft}-\gls{nep}, but both capture the same nonmonotonic trend with a minimum at 60\% Cu site occupancy (\autoref{fig:anharmonic}e)~\cite{Jiang2026CuC3N4}. We further examine frictional energy dissipation in layered materials. When coupled with the same anisotropic interlayer potential~\cite{Ouyang2018ILP}, the distilled and \gls{dft}-trained intralayer potentials yield nearly identical stick--slip force profiles for four-layer h-BN along the armchair (\autoref{fig:anharmonic}f) and zigzag directions~\cite{Bu2026HybridVdW} (\href{supp.pdf\#note:disordered-solids}{Supplementary Note~3}).

Thermal expansion provides a complementary test of anharmonicity. With PBE-D3(BJ) dispersion corrections~\cite{Ying2024NEPD3}, EqV3-distilled potentials reproduce the simultaneous interlayer expansion and in-plane contraction of COF-1~\cite{Steentjes2026COF1}, the negative thermal expansion of MOF-5 and the emergence of a volume maximum at 250--300\,K upon butoxy functionalization~\cite{Qiu2026MOF} (\href{supp.pdf\#note:disordered-solids}{Supplementary Note~3}).

In the strongly correlated material UO$_2$, anharmonic lattice vibrations, oxygen diffusion and small-polaron transport jointly govern heat conduction at elevated temperatures~\cite{Zhuang2027UO2}. The \gls{fmkd}-\gls{nep} potential distilled from EqV3-MPtrj reproduces the low-frequency acoustic peak in the thermal conductivity spectrum at 300\,K and the progressive decrease in lattice thermal conductivity from 300 to 2,600\,K. Combining the simulated lattice and ionic contributions with a small-polaron contribution calculated using published parameters yields a minimum in total thermal conductivity at 1,894\,K, compared with 2,041\,K for the \gls{dft}-\gls{nep} model (\autoref{fig:anharmonic}g). Both models reproduce the high-temperature upturn observed experimentally~\cite{Pavlov2017UO2}.

Across five semiconductor heterointerfaces, \gls{fmkd}-\gls{nep} reproduces the thermal conductance rankings predicted by \gls{dft}-\gls{nep}~\cite{Hu2026SemiCID} both among material pairs and between the two atomic terminations of each pair (\autoref{fig:anharmonic}h). For BAs/InN, \gls{fmkd}-\gls{nep} predicts conductances of 259 and 179\,MW\,m$^{-2}$\,K$^{-1}$ for the B--N and As--In terminations, respectively. The ability to resolve these differences in interfacial thermal conductance provides a basis for our subsequent high-throughput screening of metal--diamond interfaces (see \autoref{fig:diamond-itc}).

\begin{figure*}[tp]
    \centering
    \makebox[\textwidth][c]{\includegraphics[width=174mm]{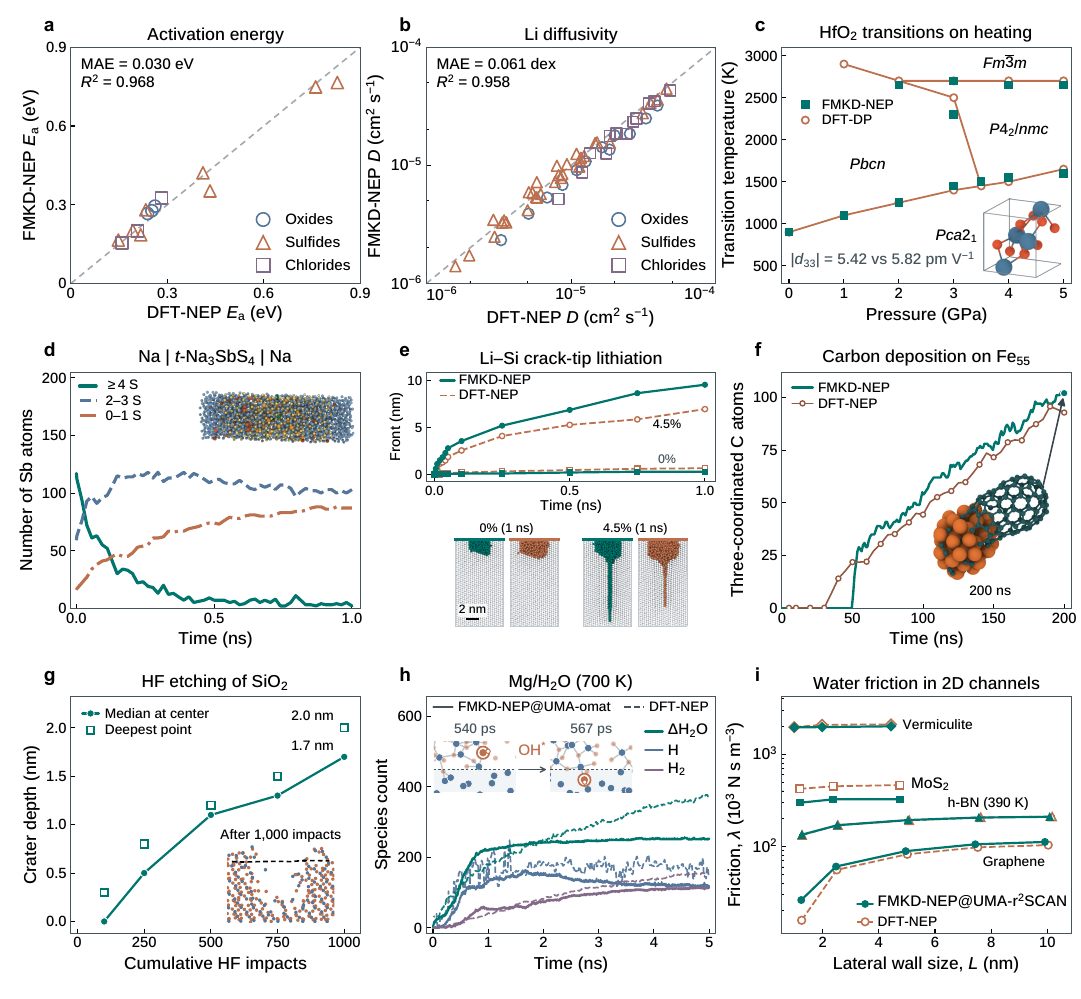}}
    \caption{\textbf{Ion transport, ferroelectricity, interfacial reactions and nanofluidic friction.}
    \textbf{a,b,} Activation energies $E_{\mathrm{a}}$ (\textbf{a}) and $\mathrm{Li^+}$ tracer diffusivities $D$ (\textbf{b}) across 14 solid electrolytes.
    \textbf{c,} Polar $\mathrm{HfO_2}$ phase transitions on heating (lines connect DFT-DP points~\cite{Fan2025HafniaPhases}) and $|d_{33}|$ at 300\,K~\cite{Ma2023HafniaSwitching}.
    \textbf{d,} Sb--S coordination at the $\mathrm{Na}\,|\,t\text{-}\mathrm{Na_3SbS_4}\,|\,\mathrm{Na}$ interface~\cite{Liu2026FIRE} at 300\,K (inset, 0.5\,ns).
    \textbf{e,} Crack-tip lithiation in Si at 600\,K~\cite{Zhang2025LiSi}.
    \textbf{f,} Three-coordinated C count during 200\,ns \gls{cnt} growth on $\mathrm{Fe_{55}}$~\cite{Hedman2024CNT,Ying2025NEPReview}.
    \textbf{g,} Crater depths during 1,000 HF impacts at 40\,eV on $\mathrm{SiO_2}$~\cite{Li2025LightPFP}. The dashed line marks the initial surface.
    \textbf{h,} Species counts at the $\mathrm{Mg/H_2O}$ interface with PBE-D3(BJ) for FMKD-NEP (solid) and DFT-NEP (dashed)~\cite{Liu2025MgDissolution}. The FMKD-NEP insets track a circled $\mathrm{OH^*}$ group as it crosses the dashed line into Mg (blue).
    \textbf{i,} Peak Green--Kubo friction versus lateral wall size $L$ at 390\,K for h-BN and 300\,K for the other channels~\cite{Lian2025Friction} (mean $\pm$ s.d.).}
    \label{fig:transport}
\end{figure*}

\vspace{0.2cm}
\resultheading{Ion transport, ferroelectricity, reactive dynamics and nanofluidic friction}

\noindent We next examine thermally activated ion transport, for which small errors in migration barriers can lead to substantial deviations in diffusivity. Across 14 oxide, sulfide and chloride solid electrolytes, EqV3-distilled potentials closely match \gls{dft}-trained models (\autoref{fig:transport}a,b). We extract activation energies from Arrhenius fits to the Li\(^+\) tracer diffusivity \(D\) at four temperatures per material. The distilled potentials achieve \glspl{mae} of 0.030\,eV in activation energy (\(R^2=0.968\)) and 0.061\,dex in \(\log_{10}D\) across all 56 temperature points (\(R^2=0.958\)). 

Beyond ionic diffusion, we examine collective atomic rearrangements during ferroelectric switching and structural phase transitions. In polar $Pca2_1$ HfO$_2$, \gls{fmkd}-\gls{nep} predicts a piezoelectric coefficient of $|d_{33}|=5.42$\,pm\,V$^{-1}$ at 300\,K, close to the $5.82$\,pm\,V$^{-1}$ predicted by a \gls{dft}-trained deep potential (DFT-DP)~\cite{Ma2023HafniaSwitching}. \gls{fmkd}-\gls{nep} also reproduces the \gls{dft} polarization-switching barriers to within 0.036\,eV\,cell$^{-1}$~\cite{Ma2023HafniaSwitching} and captures the increase in the polar-phase transition temperature with pressure~\cite{Fan2025HafniaPhases} (\autoref{fig:transport}c). In monolayer \(\mathrm{In_2Se_3}\), the distilled potential reproduces both the low-temperature polar distortion and the loss of out-of-plane polar order upon heating. The transition occurs at 800--850\,K, approximately 200\,K higher than in simulations using the PBE-trained \gls{nep} of Zhou \textit{et al.}~\cite{Zhou2025InSePhases} (\href{supp.pdf\#note:mg-h2o-reactive}{Supplementary Note~4}).

We next consider reactive systems involving extensive bond breaking and formation. At the \(\mathrm{Na}\,|\,t\text{-}\mathrm{Na_3SbS_4}\,|\,\mathrm{Na}\) interface, all 30 FIRE+SR\(^{\prime}\) trajectories reported by Liu \textit{et al.} terminated prematurely~\cite{Liu2026FIRE}. An EqV3-distilled \gls{nep} supplemented with Ziegler--Biersack--Littmark (ZBL) repulsion~\cite{Liu2023NEPZBL} completes all 40 of our numerical stability tests. In a separate 1\,ns simulation at 300\,K, the number of Sb atoms retaining at least four S neighbors falls from 117 to 2 out of 192, indicating progressive electrolyte decomposition (\autoref{fig:fmkd-workflow}c and \autoref{fig:transport}d). In pre-cracked silicon at 600\,K, \gls{fmkd}-\gls{nep} captures the coupling between tensile strain and crack-tip lithiation predicted by \gls{dft}-\gls{nep}~\cite{Zhang2025LiSi}. Both potentials predict a broad U-shaped lithiation front at zero strain and a rapidly advancing, subnanometer-wide channel at 4.5\% tensile strain (\autoref{fig:transport}e).

To probe reaction kinetics over substantially longer timescales, we simulate the catalytic growth of a single-walled \gls{cnt} on an Fe$_{55}$ nanoparticle at 1,300\,K using a distilled Fe--C potential. Over the entire 200\,ns simulation, \gls{fmkd}-\gls{nep} sustains continuous \gls{cnt} growth, with the time evolution of the number of three-coordinated carbon atoms closely following that predicted by \gls{dft}-\gls{nep} (\autoref{fig:fmkd-workflow}c and \autoref{fig:transport}f)~\cite{Hedman2024CNT,Ying2025NEPReview}. For HF etching of SiO$_2$, \gls{fmkd}-\gls{nep}@UMA-r$^2$SCAN predicts a fluorination barrier of $\sim 1$\,eV and increasing Si and O removal yields with increasing impact energy. After 1,000 impacts at 40\,eV, the maximum crater depth reaches 2.0\,nm, consistent with previous LightPFP simulations  (\autoref{fig:transport}g)~\cite{Li2025LightPFP}.
At a stepped Mg/water interface, \gls{fmkd}-\gls{nep}@UMA-omat reproduces the corrosion mechanism predicted by \gls{dft}-\gls{nep}~\cite{Liu2025MgDissolution}, capturing the rapid water dissociation and inward $\mathrm{OH^*}$ migration (\autoref{fig:transport}h). After 5\,ns, both yield $\sim$0.45 H$_2$ molecules per water molecule consumed (Supplementary Fig.~\suppfig{mg-h2o-dissolution}{34}c).

Finally, we extend our investigation of solid--liquid interfaces from chemical reactions to momentum transfer. Across four water nanochannels, \gls{fmkd}-\gls{nep}@UMA-r\(^2\)SCAN reproduces the ordering of interfacial friction coefficients predicted by the \gls{dft}-trained potentials of Lian \textit{et al.}~\cite{Lian2025Friction}, with friction increasing from graphene to h-BN, MoS\(_2\) and vermiculite (\autoref{fig:transport}i). Friction depends weakly on lateral wall size $L$ in the stiffer MoS$_2$ and vermiculite channels. In flexible graphene and h-BN channels, friction increases with $L$ as longer-wavelength thermal ripples develop~\cite{Lian2025Friction}.


\begin{figure*}[tp]
    \centering
    \makebox[\textwidth][c]{\includegraphics[width=179mm]{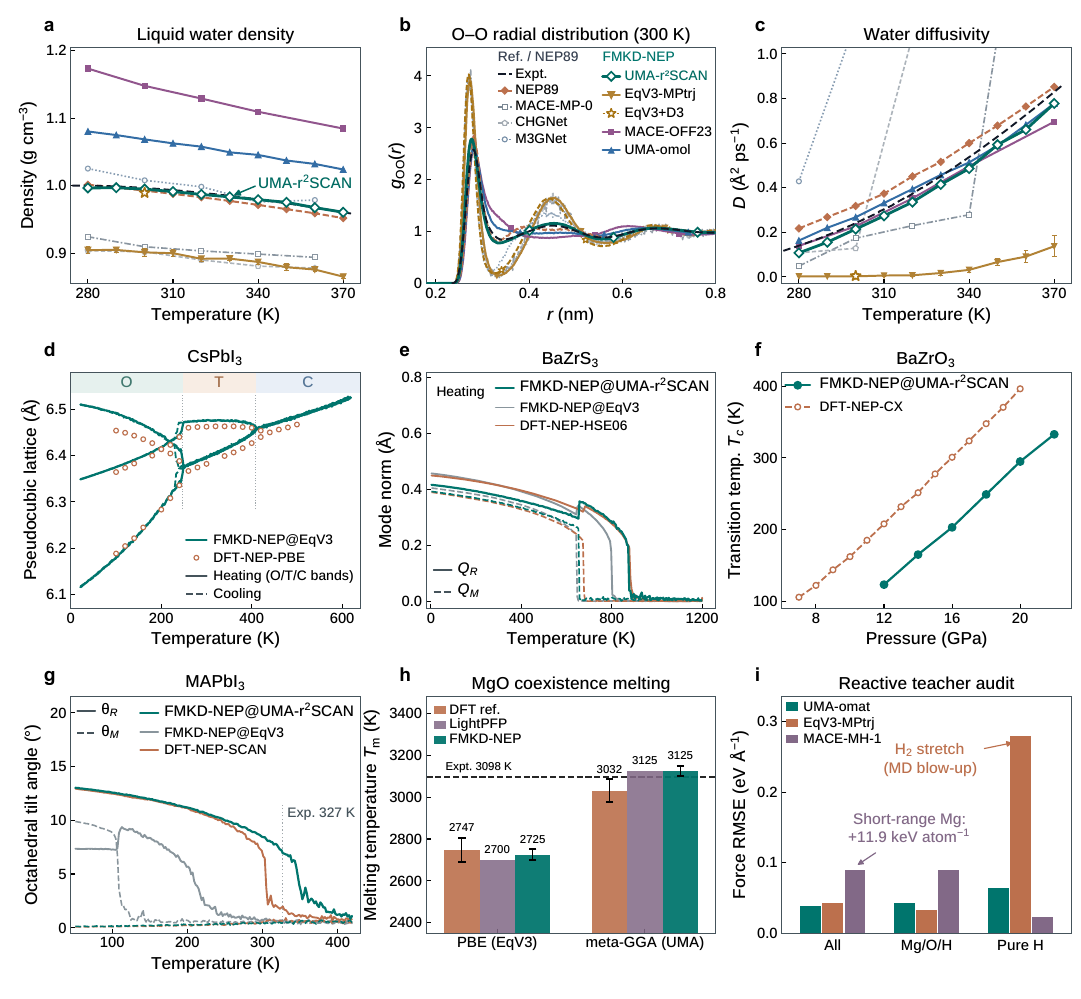}}
    \caption{\textbf{Teacher dependence of condensed-phase properties and force errors.}
    \textbf{a--c,} Liquid-water density at 1\,bar (\textbf{a}), $g_{\mathrm{OO}}(r)$ at 300\,K (\textbf{b}) and self-diffusivity $D$ (\textbf{c}) for NEP4 students trained on the same water configurations~\cite{Xu2025NEPMBpol}. EqV3+D3 adds PBE-D3(BJ) during MD\@. Comparisons include IAPWS-95~\cite{Wagner2002IAPWS}, X-ray scattering~\cite{Skinner2013WaterRDF}, NMR~\cite{Holz2000WaterSDC} and universal models~\cite{liang2026nep89}. In \textbf{a,c}, error bars show s.d.\ for the EqV3-based models.
    \textbf{d,} CsPbI$_3$ pseudocubic lattice parameters across orthorhombic (O), tetragonal (T) and cubic (C) phases, compared with DFT-NEP-PBE (circles)~\cite{Fransson2023InorganicPhaseTransitions}.
    \textbf{e,} BaZrS$_3$ antiphase ($Q_R$) and in-phase ($Q_M$) mode amplitudes versus DFT-NEP-HSE06~\cite{Kayastha2025BaZrS3}.
    \textbf{f,} BaZrO$_3$ cubic--tetragonal phase boundary on isobaric cooling compared with DFT-NEP-CX, trained on vdW-DF-cx data~\cite{Fransson2024BaZrO3}.
    \textbf{g,} MAPbI$_3$ tilt angles on cooling versus DFT-NEP-SCAN~\cite{Fransson2023HalideLandscape} and experiment~\cite{Poglitsch1987DynamicDisorder}.
    \textbf{h,} MgO melting temperatures versus DFT free-energy~\cite{Rang2019MgO} and LightPFP~\cite{Li2025LightPFP} benchmarks. FMKD-NEP error bars span the sampled coexistence intervals.
    \textbf{i,} Frozen-teacher force RMSEs against DFT on $\mathrm{Mg/H_2O}$ subsets~\cite{Liu2025MgDissolution}.}
    \label{fig:teacher}
\end{figure*}

\vspace{0.2cm}
\resultheading{Teacher dependence and predictive reliability of distilled potentials}

\noindent The preceding nanofluidic simulations reveal a pronounced sensitivity of water transport to teacher selection. In graphene channels ($L\approx 5$\,nm) at 300\,K, the UMA-r$^2$SCAN student predicts an in-plane water diffusivity 31 times that of the EqV3-MPtrj student (\href{supp.pdf\#note:water-teachers}{Supplementary Note~5}). To examine whether this sensitivity extends to bulk water, we train four \gls{nep} students using the same architecture and training configurations~\cite{Xu2025NEPMBpol}, varying only the teacher.
At 300\,K, the EqV3-MPtrj student predicts an overstructured liquid with a low density of 0.901\,g\,cm$^{-3}$ and negligible molecular diffusion \mbox{(\autoref{fig:teacher}a--c)}. Adding PBE-D3(BJ) dispersion corrections~\cite{Grimme2011D3BJ} during \gls{md} raises the predicted density to 0.989\,g\,cm$^{-3}$, within 1\% of experiment, yet the self-diffusivity remains only 1.5\% of the experimental value. The UMA-omol and MACE-OFF23 students, in contrast, overestimate the density, predicting 1.069 and 1.148\,g\,cm$^{-3}$, respectively.

Among the four students, only the UMA-r$^2$SCAN student simultaneously reproduces the experimental density, oxygen--oxygen radial distribution function and self-diffusivity of liquid water (\autoref{fig:teacher}a--c and \href{supp.pdf\#note:water-teachers}{Supplementary Note~5}). Across 280--370\,K, simulations of 24,576 atoms yield \glspl{mae} of 0.0015\,g\,cm$^{-3}$ in density and 0.039\,\AA$^2$\,ps$^{-1}$ in self-diffusivity relative to experiment~\cite{Wagner2002IAPWS,Holz2000WaterSDC}.

The influence of teacher choice extends from the structure and dynamics of liquids to octahedral tilting in $ABX_3$ perovskites. In CsPbI$_3$, \gls{fmkd}-\gls{nep}@EqV3-MPtrj reproduces both the orthorhombic--tetragonal--cubic heating sequence and the thermal hysteresis predicted by DFT-NEP-PBE (\autoref{fig:teacher}d)~\cite{Fransson2023InorganicPhaseTransitions}. In BaZrS$_3$, the EqV3-MPtrj and UMA-r$^2$SCAN students both predict the orthorhombic--tetragonal transition near 650\,K. For the tetragonal--cubic transition, however, their predictions differ markedly (800 and 875\,K, respectively). The UMA-r$^2$SCAN prediction closely matches the DFT-NEP-HSE06 value of 880\,K (\autoref{fig:teacher}e)~\cite{Kayastha2025BaZrS3}. In BaZrO$_3$, \gls{fmkd}-\gls{nep}@UMA-r$^2$SCAN reproduces the nearly linear increase in the cubic--tetragonal transition temperature with pressure predicted by DFT-NEP-CX, although the phase boundary is shifted toward higher pressures (\autoref{fig:teacher}f)~\cite{Fransson2024BaZrO3}. For MAPbI$_3$, switching from EqV3-MPtrj to UMA-r$^2$SCAN raises the predicted cubic--tetragonal transition temperature on cooling from 208 to 346\,K, closer to the experimental value of 327\,K\@. Under the same cooling protocol, DFT-NEP-SCAN predicts 304\,K (\autoref{fig:teacher}g and \href{supp.pdf\#note:perovskite-phase-transitions}{Supplementary Note~6})~\cite{Fransson2023HalideLandscape,Poglitsch1987DynamicDisorder}. These results suggest that distilled potentials capture the qualitative features of structural phase transitions while quantitative transition temperatures and phase boundaries remain sensitive to teacher choice.

The sensitivity of phase stability to teacher choice also extends to melting. In solid--liquid coexistence simulations of MgO, the predicted melting temperature increases by $\sim 400$\,K, from $2{,}725\pm25$\,K with \gls{fmkd}-\gls{nep}@EqV3-MPtrj to $3{,}125\pm25$\,K with \gls{fmkd}-\gls{nep}@UMA-r$^2$SCAN (\autoref{fig:teacher}h). This trend agrees with independent \gls{dft} free-energy calculations using PBE ($2{,}747$\,K) and SCAN ($3{,}032$\,K), with the UMA-r$^2$SCAN-based prediction differing from the experimental value ($3{,}098$\,K) by less than 1\%~\cite{Rang2019MgO}.

Beyond assessing bulk physical properties, teacher selection for reactive systems requires evaluating accuracy across distinct chemical environments. Overall force errors can mask inaccuracies in the H--H interactions that govern H\(_2\) evolution during Mg corrosion~\cite{Liu2025MgDissolution}. UMA-omat and EqV3-MPtrj have similar overall force \glspl{rmse}, but their errors on hydrogen-only configurations differ by more than a factor of four (0.064 versus 0.279\,eV\,\AA$^{-1}$, \autoref{fig:teacher}i). UMA-omat also avoids the large energy errors of MACE-MH-1 for compressed Mg (\href{supp.pdf\#note:mg-h2o-reactive}{Supplementary Note~4}). We therefore use UMA-omat to label a training set that includes H$_2$ dissociation pathways and reacted interfaces. The resulting NEP+ZBL potential remained stable for 5\,ns at 700\,K without spurious hydrogen clustering (\autoref{fig:transport}h). Together, these results highlight the importance of selecting teachers according to both the material and the physical process of interest.

\begin{figure*}[tp]
    \centering
    \makebox[\textwidth][c]{\includegraphics[width=178mm]{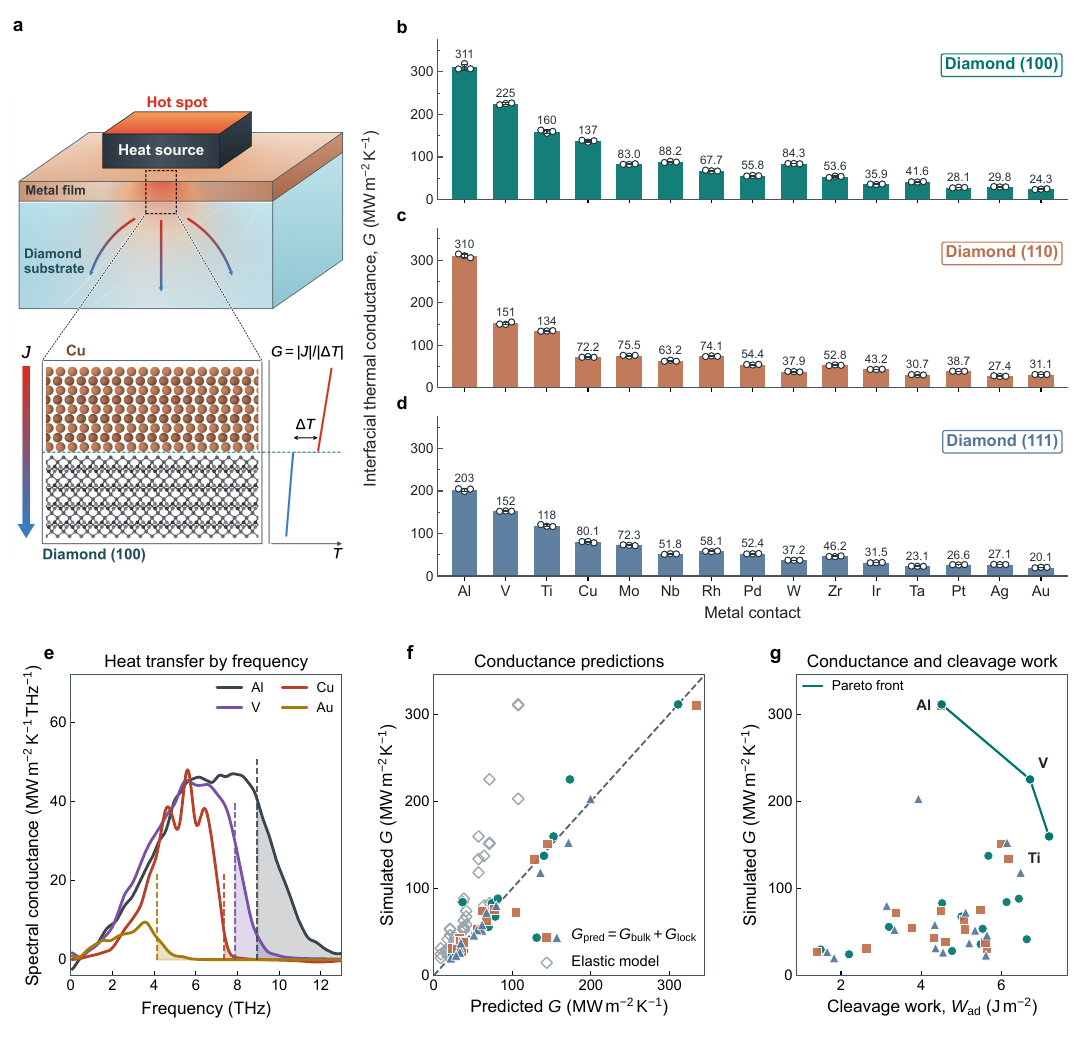}}
    \caption{\textbf{Heat transfer across 45 metal--diamond interfaces.}
    \textbf{a,} Metal-on-diamond heat spreader and interfacial conductance $G=|J|/|\Delta T|$. The device schematic shows heat flow into diamond.
    \textbf{b--d,} Interfacial lattice thermal conductance of 15 metals on diamond(100), (110) and (111). Bars show mean $\pm$ s.d.\ and circles show individual runs.
    \textbf{e,} Metal-side spectral conductance on diamond(100). Dashed lines mark bulk cutoffs ($\nu_{\mathrm{band}}$) and shading indicates weight above $\nu_{\mathrm{band}}$.
    \textbf{f,} NEMD conductance versus leave-one-metal-out predictions from Eq.~\eqref{eq:diamond-scaling} (filled symbols) and predictions from the full-Brillouin-zone elastic diffuse mismatch model (DMM, open diamonds)~\cite{Reddy2005DispersionDMM}.
    \textbf{g,} Conductance versus cleavage work $W_{\mathrm{ad}}$ from the frozen teacher. The line marks the diamond(100) Pareto frontier (Al, V and Ti). Filled symbols in \textbf{f,g} use the facet colors in \textbf{b--d}.}
    \label{fig:diamond-itc}
\end{figure*}

\vspace{0.2cm}
\resultheading{High-throughput screening and scaling of interfacial thermal conductance}

\noindent Having established the predictive capabilities of distilled potentials, we apply \gls{fmkd} to screen 45 metal--diamond interfaces for high thermal conductance. These interfaces are critical for heat dissipation in high-power electronics (\autoref{fig:diamond-itc}a). Previous \gls{mlp} studies have examined heat transport across diamond interfaces with Al, Zr, Mo and Au~\cite{Adnan2024MetalDiamondTBC} and with Cu~\cite{Sun2025CuDiamondTransport,Chen2026CuDiamondCompression}. Starting from bulk crystals, we distill 15 binary metal--carbon potentials from frozen EqV3-MPtrj without additional \gls{dft} calculations. The students reproduce bulk metal phonon frequencies with a median \gls{rmse} of 0.161\,THz and predict interfacial normal stiffnesses that correlate closely with those of the teacher (\(r=0.895\)). We perform a cumulative 0.85 \(\mu\)s of \gls{md} simulations, screening each metal on diamond(100), (110) and (111) using \gls{nemd} supercells containing 112,800--178,080 atoms.

The interfacial lattice thermal conductance ($G$) spans a 15.5-fold range, from $20.1\pm0.8$\,MW\,m$^{-2}$\,K$^{-1}$ for Au/diamond(111) to $311.1\pm7.1$\,MW\,m$^{-2}$\,K$^{-1}$ for Al/diamond(100) (\autoref{fig:diamond-itc}b--d), overlapping experimental values of 30--280\,MW\,m$^{-2}$\,K$^{-1}$ reported for Cu, Cr, Nb, Mo and W on diamond~\cite{Monachon2012TransitionMetals}. Two systematic trends emerge. First, lighter metals with higher phonon cutoff frequencies (Al, V, Ti and Cu) generally exhibit higher conductance than heavier metals with softer phonon spectra (Ta, Ir, Pt, Ag and Au). Second, \(G\) depends strongly on diamond surface orientation. All 15 metals exhibit higher conductance on diamond(100) than on diamond(111), with mean conductance increasing by 42.6\%. Eleven metals reach their highest conductance on (100) and the other four on (110).

Bulk phonon bandwidth alone cannot explain these variations. Mo, Cu and Ti have similar bulk phonon cutoff frequencies (\(\nu_{\max}=7.13\)--\(7.57\)\,THz), yet their conductances on diamond(100) are 83.0, 137.3 and 159.6\,MW\,m$^{-2}$\,K$^{-1}$, respectively. To identify additional factors governing interfacial heat transfer, we examine the frequency-resolved heat current. On diamond(100), the fraction of the metal-side spectral heat current above the bulk metal band-path cutoff \(\nu_{\mathrm{band}}\) reaches 18.8\% for Al and 9.4\% for V (\autoref{fig:diamond-itc}e and \href{supp.pdf\#note:diamond-scaling}{Supplementary Note~7}). These high-frequency contributions suggest that the metal--carbon bonding modifies the vibrational spectrum near the interface. On the diamond side, the fraction of heat current above \(\nu_{\mathrm{band}}\) averages 44--58\% depending on the facet, consistent with anharmonic frequency redistribution near the interface.

Beyond the frequency dependence, the facet dependence of \(G\) is accompanied by systematic changes in lateral interfacial coupling. The mean shear-to-normal stiffness ratio $K_{\parallel}/K_{\perp}$ rises from 0.101 on diamond(111) to 0.153 on (110) and 0.285 on (100). This trend is consistent with the change in interfacial bonding geometry from one surface-normal bond per surface carbon atom on diamond(111) to two inclined bonds on diamond(100), favoring the coupling of in-plane vibrations across the interface. The mean in-plane contribution to the metal-side heat current likewise rises from 29.4\% on (111) to 41.3\% on (100).

Motivated by these observations, we propose a physics-inspired scaling relation that combines a facet-independent contribution from bulk vibrational properties with a facet-dependent contribution from interfacial shear coupling,
\begin{equation}
    \label{eq:diamond-scaling}
    \begin{aligned}
        G_{\mathrm{pred}} &= G_{\mathrm{bulk}} + G_{\mathrm{lock}}, \\
        G_{\mathrm{bulk}} &= \tilde{c}_{1}\frac{k_{\mathrm{B}}}{a_{\mathrm{C}}^{2}}\,\nu_{\max}\sqrt{\frac{m_{\mathrm{C}}}{M}}, \\
        G_{\mathrm{lock}} &= \tilde{c}_{2}\frac{k_{\mathrm{B}}}{a_{\mathrm{C}}^{2}}\left(\frac{\nu_{\max}}{\nu_{\mathrm{C}}}\right)^{\!2}\eta_M\,\nu_{\mathrm{sh}}.
    \end{aligned}
\end{equation}

Here \(k_{\mathrm{B}}/a_{\mathrm{C}}^2\) sets the characteristic vibrational heat capacity per unit area. In \(G_{\mathrm{bulk}}\), \(\nu_{\max}\) sets the metal phonon bandwidth and \(\sqrt{m_{\mathrm{C}}/M}\) accounts for atomic inertia, where \(M\) and \(m_{\mathrm{C}}\) are the atomic masses of the metal and carbon, respectively. \(G_{\mathrm{lock}}\) introduces facet dependence through the characteristic interfacial shear frequency \(\nu_{\mathrm{sh}}=(2\pi)^{-1}\sqrt{K_{\parallel}a_{\mathrm{C}}^2/M}\), where \(K_{\parallel}\) is the interfacial shear stiffness per unit area. Inspired by the quadratic frequency dependence of the number of phonon channels in the three-dimensional Debye approximation, we introduce the factor \((\nu_{\max}/\nu_{\mathrm{C}})^2\) to represent the relative vibrational bandwidth of the metal and diamond. The mass-matching factor \(\eta_M=4m_{\mathrm{C}}M/(m_{\mathrm{C}}+M)^2\) is motivated by energy transfer in a one-dimensional elastic collision. The diamond reference parameters are fixed at \(a_{\mathrm{C}}=1.787\) \AA, \(\nu_{\mathrm{C}}=39.35\) THz and \(m_{\mathrm{C}}=12.011\) amu.

Fitting Eq.~\eqref{eq:diamond-scaling} to all 45 interfaces gives two dimensionless coefficients, \(\tilde{c}_1=0.045\) and \(\tilde{c}_2=3.64\) (\href{supp.pdf\#note:diamond-scaling}{Supplementary Note~7}). With both coefficients independently refitted in each training fold, the scaling relation achieves \(R^2=0.959\) (MAE = 8.67\,MW\,m$^{-2}$\,K$^{-1}$, MAPE = 13.1\%) in 15-fold leave-one-metal-out cross-validation and \(R^2=0.951\) in three-fold leave-one-facet-out cross-validation. By comparison, the full-Brillouin-zone elastic \gls{dmm}~\cite{Reddy2005DispersionDMM} underestimates $G$ for all 45 interfaces (\(R^2=0.21\)) and fails to capture its facet dependence (\autoref{fig:diamond-itc}f). On diamond(100), the \gls{dmm} predicts \(G_{\mathrm{Mo}}>G_{\mathrm{Cu}}>G_{\mathrm{Ti}}\), reversing the \gls{nemd} ordering.

To assess the role of interfacial shear coupling, we compare Eq.~\eqref{eq:diamond-scaling} with an optimized bulk-only power law, which achieves \(R^2=0.859\) in leave-one-metal-out cross-validation. Holding \(K_{\parallel}\) constant lowers \(R^2\) from 0.959 to 0.837 and nearly doubles the \gls{mae} to 15.73\,MW\,m$^{-2}$\,K$^{-1}$, whereas removing \(\eta_M\) lowers \(R^2\) to 0.891. The interfacial shear term also captures part of the facet dependence of thermal conductance, as shown by the conductance differences between pairs of diamond facets for each metal (Supplementary Fig.~\suppfig{diamond-facet-pairs}{41}). These results identify interfacial shear stiffness as a key descriptor of thermal conductance that complements bulk vibrational properties.

For heat-spreader design, we jointly screen thermal conductance and interfacial adhesion by combining $G$ from the distilled potentials with the rigid cleavage work \(W_{\mathrm{ad}}\) from frozen EqV3-MPtrj (\autoref{fig:diamond-itc}g). The two properties correlate weakly across the 45 interfaces (\(r=0.315\)). Heavy carbide-forming metals such as W and Ta adhere strongly to diamond but exhibit relatively low interfacial thermal conductance. Three contacts on diamond(100) define the Pareto front. Al gives the highest conductance ($G=311.1$\,MW\,m$^{-2}$\,K$^{-1}$, $W_{\mathrm{ad}}=4.51$\,J\,m$^{-2}$), and Ti gives the strongest adhesion ($W_{\mathrm{ad}}=7.19$\,J\,m$^{-2}$, $G=159.6$\,MW\,m$^{-2}$\,K$^{-1}$). Replacing Ti with V increases conductance by 41\% to 225.0\,MW\,m$^{-2}$\,K$^{-1}$ while reducing the cleavage work by only 7\% to 6.71\,J\,m$^{-2}$. At room temperature, the thermal expansion mismatch with diamond is also smaller for V than for Al~\cite{Ekin2006MaterialsProperties}. These findings identify V as a promising candidate for metallizing diamond(100) heat spreaders.

\vspace{0.5cm}
\noindent\textbf{DISCUSSION}\par\nobreak

\noindent \gls{fmkd} combines the broad chemical coverage of atomistic foundation models with the computational efficiency of compact, task-specific potentials, enabling large-scale \gls{md} without additional \gls{dft} training labels. This extends high-throughput materials screening beyond static properties~\cite{Curtarolo2013HighThroughput,Merchant2023Scaling} to dynamical properties governed by collective atomic motion at finite temperatures and under nonequilibrium conditions. However, high-fidelity distillation can preserve systematic biases inherited from the teacher. Reliable screening therefore depends on selecting a teacher suited to the target material and physical process. Conventional static benchmarks alone provide only a partial guide to this choice~\cite{riebesell2025matbench,Morrow2023Validation}. For a broad range of inorganic solids, the PBE-level EqV3-MPtrj model provides reliable training labels for simulations of plastic deformation, defect evolution, thermal transport and ion migration. For layered and porous materials, dispersion corrections help describe weak interatomic interactions. In liquid water, however, the EqV3-MPtrj student predicts an overstructured liquid with severely suppressed diffusion even after dispersion corrections bring the density close to experiment. Among the teachers tested, UMA-r$^2$SCAN improves predictions of water structure and diffusivity, selected perovskite phase transitions and MgO melting. Differences in the underlying exchange--correlation functionals, pseudopotentials and training data coverage may all contribute to these variations. Reactive interfaces further require accurate descriptions of the local chemical environments involved in bond breaking and formation.

Across the 45 metal--diamond interfaces, neither adhesion alone nor the elastic \gls{dmm} adequately captures the variation in thermal conductance. Our scaling relation combines the effects of bulk phonon bandwidth and atomic mass with interfacial shear stiffness, accounting for the dependence of thermal conductance on both metal species and crystal orientation. The importance of interfacial shear stiffness highlights the role of lateral vibrational coupling in heat transfer across solid interfaces. The higher shear stiffness of diamond(100) interfaces is consistent with their systematically higher conductance relative to diamond(111). These results also highlight the trade-off between thermal conductance and adhesion in diamond metallization. Among the interfaces screened, V/diamond(100) offers a favorable balance between thermal conductance and adhesion, supporting its potential for diamond heat-spreader applications.

Our current screening focuses on idealized metal--diamond interfaces, whereas surface preparation can strongly influence interfacial heat transfer. For example, oxygen plasma treatment of diamond increased the thermal conductance of Cr--diamond interfaces elevenfold~\cite{Monachon2012TransitionMetals}. Combining \gls{fmkd} with active learning~\cite{Lian2026ActiveLearningDistillation} could extend our screening from idealized bicrystals to interfaces with different surface terminations, nanoscale roughness and carbide interlayers. Pairing large-scale \gls{nemd} with uniaxial tensile simulations would further allow us to assess how these structural features influence both thermal conductance and interfacial strength. More broadly, by making collective and nonequilibrium properties accessible to high-throughput screening, \gls{fmkd} offers a general route toward the computational design of materials and interfaces under realistic operating conditions.

\vspace{0.5cm}
\noindent\textbf{METHODS}

\noindent\textbf{Distillation workflow, dispersion corrections, and performance evaluation.}
For existing datasets, we used frozen foundation models to compute single-point energies, forces and, where applicable, virials in native precision without geometry relaxation. When no dataset was available, we started from equilibrium crystal or interface structures, sampled configurations by iterative committee-guided MD, and labeled all frames with the frozen teacher. We used the \texttt{uma-s-1p2p1} and \texttt{uma-s-1p2p1-ft-r2scan} checkpoints for UMA~\cite{Wood2025UMA}, MACE-MH-1 and MACE-OFF23 for MACE~\cite{batatia2025macemh1,Kovacs2025MACEOFF}, and the Max variant of DPA-4.1~\cite{li2026dpa4}.

Depending on the system, we incorporated PBE-D3(BJ) dispersion corrections~\cite{Grimme2011D3BJ} either during training data generation or during \gls{md}. For COF-1, we added the correction directly to the EqV3 labels before training. For MOF-5, we applied it during \gls{md} with both the EqV3-distilled potential and the \gls{dft}-\gls{nep} reference. We followed the same procedure for Mg corrosion with the UMA-omat student and for the EqV3+D3 bulk-water control.

The training labels from UMA-omol, MACE-OFF23 and UMA-odac already included contributions from VV10, D3(BJ) and D3, respectively, so no further correction was needed. For bulk and confined water, we used UMA-r$^2$SCAN without additional dispersion corrections during either training or \gls{md}.

Student potentials (NEP4, or NEP4+ZBL for high-energy collisions and reactive close contacts~\cite{Liu2023NEPZBL}) were trained with TorchNEP~\cite{wu2026torchnep}, \GPUMD{}~\cite{Xu2025-GPUMD} or the Wisevolve Potential Trainer (WPT)~\cite{Bu2026WPT}. \href{supp.pdf\#tab:student-settings}{Supplementary Table~S9} lists the teachers, cutoffs and ZBL settings for selected EqV3 students in Figs.~2--4. For the throughput benchmark, we trained FMKD-DPA4C with DeePMD-kit~\cite{Zeng2025DeePMDkit} and FMKD-ACE with pacemaker~\cite{Bochkarev2022Pacemaker}. We computed static properties and phonons after full cell and atomic relaxation using Phonopy~\cite{Togo2023Phonopy}, GPUMDkit~\cite{Yan2026GPUMDkit} and Calorine~\cite{Lindgren2024Calorine}. We ran production MD in \GPUMD{}~\cite{Xu2025-GPUMD} with or without the Wisevolve Potential Engine (WPE)~\cite{Bu2026WPE}, or in LAMMPS~\cite{LAMMPS}. We measured NVE throughput (\autoref{fig:performance-metals}b) for periodic fcc Cu cells of 256 to 1,048,576 atoms on one NVIDIA RTX~4090D GPU.

\vspace{0.35cm}
\noindent\textbf{Mechanical properties and defect dynamics in metals and alloys.}
We trained six NEP4+ZBL potentials for 16 metals, each on the same 99,552 UNEP-v1 structures~\cite{song2024-NEP16} relabeled by a different teacher. Separately, a five-element AlCoCrFeNi potential was trained from scratch by committee-guided active learning on 1,628 EqV3-MPtrj-labeled configurations for comparison with LightPFP~\cite{Li2025LightPFP}. Supplementary Figs.~\suppfig{phonon-bcc}{1}--\suppfig{hea-defects}{9} and \href{supp.pdf\#tab:elastic-constants}{Supplementary Tables~S1}--\href{supp.pdf\#tab:external-alloy-mae}{S5} report the elemental and alloy benchmarks.

Using FMKD-NEP@EqV3-MPtrj, we subjected polycrystalline CuMoTaVW~\cite{Ying2025NEPReview} to 50 tension--compression cycles (574,278 atoms, $\pm 6\%$ strain, 240\,ps period, 12\,ns), uniaxial compression at 300\,K (1,221,240 atoms, \mbox{$1.99\times10^8$\,s$^{-1}$} to 29.9\% strain), and a 10\,ps piston impact at 1\,km\,s$^{-1}$ in a 1,072,311-atom cell (Supplementary Figs.~\suppfig{cumotavw-compression}{10}--\suppfig{cumotavw-impact}{12}). Primary radiation damage in 16-million-atom equimolar bcc MoTaVW at 300\,K was simulated with a 100\,keV $[135]$ displacement cascade using electronic stopping and adaptive time steps ($\le 1$\,fs, $\Delta r_{\max}\le 0.015$\,\AA{})~\cite{song2024-NEP16}. We identified vacancies and self-interstitials by Wigner--Seitz analysis and clustered them using second- and third-nearest-neighbor cutoffs. Task-specific potentials were also tested on Cu phonons and shock Hugoniots and on Pt(100) surface reconstruction (Supplementary Figs.~\suppfig{cu-student-phonons}{13}--\suppfig{pt-reconstruction}{16})~\cite{Zhou2026NEPCuCPreprint,Ying2025NEPReview}.

For lamellar Ti--Al--Nb, we used an EqV3-MPtrj-distilled potential for static benchmarks and uniaxial tension at 900\,K. We stretched 1,075,008-atom polysynthetically twinned $\gamma\text{-TiAl}/\alpha_2\text{-Ti}_3\text{Al}$ supercells with 0 and 8\,at.\% $\mathrm{Nb_{Ti}}$ ($33.1\times53.0\times10.3$\,nm$^3$) at \mbox{$4.90\times10^8$\,s$^{-1}$} to 35\% strain~\cite{Zhao2024TiAlNbNEP,Zhao2026TiAlNbActa}. We analyzed defects by polyhedral template matching and dislocation extraction in OVITO (Supplementary Figs.~\suppfig{tialnb-static-gsfe}{17}--\suppfig{tialnb-tension}{18}). For W--H, we trained a separate NEP on EqV3-MPtrj labels. We equilibrated a 65,277-atom bcc W cell containing a 1\,nm-radius void at 600\,K, loaded it with hydrogen over 5,000 intervals (5.45\,ns) by trial $\mathrm{H_2}$ insertions within $r\le 0.8$\,nm ($d_{\mathrm{H-H}}>1.30$\,\AA{}, $d_{\mathrm{W-H}}>1.85$\,\AA{}), and computed core pressures from virial and kinetic terms~\cite{Bao2026Tungsten} (Supplementary Figs.~\suppfig{wh-benchmarks}{19}--\suppfig{wh-populations}{20} and \href{supp.pdf\#tab:wh-static}{Supplementary Table~S6}).

\vspace{0.35cm}
\noindent\textbf{Lattice dynamics and thermal transport.}
For cement hydrates, an eight-element NEP was trained on EqV3-MPtrj labels for the 69,506 structures of Pan \textit{et al.}~\cite{Pan2025CeNEP} and tested on Ca--Si--O--H and eight-element benchmarks as well as elastic tensors of jennite and 9, 11, and 14\,\AA{} tobermorite (Supplementary Figs.~\suppfig{cement-hydrates}{21}--\suppfig{cement-hydrate-elasticity}{22}). We calculated thermal conductivities from canonical (NVT) HNEMD simulations of amorphous carbon (6\,ns) and amorphous $\mathrm{SiO_2}$ (4\,ns) in \GPUMD{} with harmonic Bose quantum corrections~\cite{Fan2019HNEMD,liang2023mechanisms} (Supplementary Fig.~\suppfig{amorphous-comparisons}{23}).

For six monolayer dichalcogenides, we computed phonon dispersions and averaged 300\,K armchair thermal conductivities over three 20\,ns HNEMD runs using published effective thicknesses~\cite{Jiang2026TMDHybrid}. We simulated in-plane thermal transport in Cu@g-C$_3$N$_4$ at 11 Cu loadings ($f_{\mathrm{Cu}}$)~\cite{Jiang2026CuC3N4}. In four-layer h-BN with H-passivated edges, we drove the top slider along the armchair and zigzag directions~\cite{Bu2026HybridVdW}. We computed thermal expansion in COF-1 (100--600\,K) and parent and functionalized MOF-5 (100--450\,K) by isothermal--isobaric (NPT) MD. Supplementary Figs.~\suppfig{tmd-phonons}{24}--\suppfig{porous-thermal-expansion}{26} show the phonon dispersions, sliding forces and thermal strains.

For $\mathrm{UO_2}$, we used an EqV3-MPtrj-distilled potential to compute the 300\,K phonon density of states, lattice thermal conductivity from 300 to 2,600\,K and oxygen diffusivity. To obtain the total thermal conductivity, we combined the fitted lattice conductivity, the ionic contribution from oxygen diffusion and the small-polaron contribution calculated using published parameters~\cite{Zhuang2027UO2} (Supplementary Fig.~\suppfig{uo2-transport}{27}). For each of five semiconductor pairs, we trained one NEP4+ZBL student on EqV3-OMat24 labels and averaged the interfacial conductance over three runs per termination~\cite{Hu2026SemiCID,Zhou2026SemiconductorDistillation}.

\vspace{0.35cm}
\noindent\textbf{Solid electrolytes, ferroelectrics, reactive interfaces, and nanofluidic friction.}
We compared 13 EqV3-MPtrj-distilled NEPs against DFT-trained NEPs fitted to the same structures across 14 solid electrolytes ($\alpha$- and $\beta$-$\mathrm{Li_3PS_4}$ shared one model). We calculated Li$^+$ tracer diffusivities from matched 1\,ns NVT trajectories at four temperatures per material (56 conditions, Supplementary Fig.~\suppfig{electrolyte-arrhenius}{28}). For each material and potential, we extracted the activation energy by fitting the diffusivities to the Arrhenius relation
\begin{equation}
    D(T)=D_0\exp\!\left(-\frac{E_{\mathrm{a}}}{k_{\mathrm{B}}T}\right),
    \label{eq:arrhenius}
\end{equation}
where $D_0$ is the prefactor, $E_{\mathrm{a}}$ is the activation energy and $k_{\mathrm{B}}$ is the Boltzmann constant.

For HfO$_2$, we calculated the magnitude of the piezoelectric coefficient $d_{33}$ at 300\,K and the energy barriers to polarization switching~\cite{Ma2023HafniaSwitching}. We also tracked phase transitions on heating at pressures from 0 to 5\,GPa~\cite{Fan2025HafniaPhases}. For monolayer $\mathrm{In_2Se_3}$, we monitored the loss of out-of-plane polar order upon heating~\cite{Zhou2025InSePhases} (Supplementary Figs.~\suppfig{ferro-fixed-paths}{29}--\suppfig{ferro-heating}{30}).

We trained an NEP4+ZBL potential for the $\mathrm{Na}\,|\,t\text{-}\mathrm{Na_3SbS_4}\,|\,\mathrm{Na}$ interface using committee-sampled structures labeled by EqV3-MPtrj. We ran 40 stability tests on 2,712-atom cells and tracked Sb--S coordination (2.85\,\AA{} cutoff) in a separate 1\,ns NVT trajectory at 300\,K. For crack-tip lithiation, we simulated a pre-cracked slab of 25,632 Si atoms at 600\,K under fixed tensile strains ranging from 0 to 5.2\%~\cite{Zhang2025LiSi}. Supplementary Figs.~\suppfig{battery-sei}{31}--\suppfig{lisi-supp}{32} show the interface reconstruction and lithiation front.

We used an EqV3-MPtrj-distilled Fe--C potential to simulate \gls{cnt} growth on $\mathrm{Fe_{55}}$ at 1,300\,K for 200\,ns~\cite{Hedman2024CNT}. For HF etching of $\mathrm{SiO_2}$, we used the UMA-r$^2$SCAN student to evaluate reaction barriers and etch yields (Supplementary Fig.~\suppfig{sio2-path-yield}{33}) and to simulate 1,000 sequential 40\,eV impacts on a 72,000-atom slab~\cite{Li2025LightPFP}.

For Mg corrosion, the \texttt{omat} head of \texttt{uma-s-1p2p1} targets the PBE/PBE+$U$ reference level of OMat24~\cite{Wood2025UMA,barrosluque2026omat24}. We used its predictions without added D3 for both distillation and the force comparison in \autoref{fig:teacher}i. Following Liu \textit{et al.}~\cite{Liu2025MgDissolution}, we applied PBE-D3(BJ)~\cite{Grimme2011D3BJ} only during MD of the stepped 2,430-atom $\mathrm{Mg/H_2O}$ interface (700\,K, 5\,ns).

For water confined in graphene, h-BN, $\mathrm{MoS_2}$ and vermiculite channels, we trained potentials on structures from Lian \textit{et al.}~\cite{Lian2025Friction} relabeled with UMA-r$^2$SCAN. The simulations covered lateral wall sizes $L$ from 1.0 to 10.1\,nm. We calculated the in-plane water diffusivity $D_{xy}$ and characterized wall rippling by the root-mean-square out-of-plane displacement of the wall atoms. We used the Green--Kubo relation to obtain the water--wall friction coefficient $\lambda$ (Supplementary Fig.~\suppfig{water-friction-supp}{35}). For each channel material, we fitted the peak friction coefficient to
\begin{equation}
    \lambda(L)=\lambda_\infty-\frac{k}{L},
    \label{eq:friction}
\end{equation}
where $\lambda_\infty$ is the large-system limit and $k$ is the finite-size correction coefficient.

\vspace{0.35cm}
\noindent\textbf{Teacher comparisons for water, perovskites and MgO.}
We trained four NEP4 water potentials (6/4\,\AA{} cutoffs, 60 neurons) on the same 1,250 configurations from Xu \textit{et al.}~\cite{Xu2025NEPMBpol}, using separate labels from UMA-r$^2$SCAN, UMA-omol, MACE-OFF23 and EqV3-MPtrj. Using each potential, we calculated the density and self-diffusivity of liquid water from 280 to 370\,K and the oxygen--oxygen radial distribution function $g_{\mathrm{OO}}(r)$ at 300\,K (\autoref{fig:teacher}a--c).

For perovskite phase transitions, we relabeled reference structures for $\mathrm{CsPbI_3}$, $\mathrm{BaZrS_3}$, $\mathrm{BaZrO_3}$, and $\mathrm{MAPbI_3}$~\cite{Fransson2023InorganicPhaseTransitions,Kayastha2025BaZrS3,Fransson2024BaZrO3,Fransson2023HalideLandscape} with the teachers listed in \href{supp.pdf\#tab:perovskite-benchmarks}{Supplementary Table~S7}. We tracked phase evolution (\href{supp.pdf\#note:perovskite-phase-transitions}{Supplementary Note~6} and Supplementary Figs.~\suppfig{cspbi3-bazrs3-validation}{36}--\suppfig{mapbi3-validation}{38}) during 200\,ns thermal cycling in $\mathrm{CsPbI_3}$ (61,440 atoms), 6\,K\,ns$^{-1}$ heating in $\mathrm{BaZrS_3}$ (40,960 atoms), pressure and temperature scans in $\mathrm{BaZrO_3}$ (8,640--20,480 atoms), and temperature scans in $\mathrm{MAPbI_3}$ (18,432 atoms). Melting temperatures of MgO were bracketed on a 50\,K grid using 16,000-atom solid--liquid coexistence trajectories and are reported as interval midpoints and half-widths (Supplementary Fig.~\suppfig{mgo-coexistence}{39}).

\vspace{0.35cm}
\noindent\textbf{Thermal transport and adhesion at metal--diamond interfaces.}
We sampled bulk and interfacial configurations from Materials Project crystals~\cite{Jain2013MaterialsProject} using MACE-MH-1~\cite{batatia2025macemh1} trajectories at 300--900\,K, static perturbations and one round of active learning in \GPUMD{}. Frozen EqV3-MPtrj supplied all training labels for the 15 binary NEP4+ZBL potentials (3,180 structures each, 6/5\,\AA{} cutoffs, 80 neurons). These potentials were run in \GPUMD{}-WPE~\cite{Xu2025-GPUMD,Bu2026WPE} on 45 orthogonal single-interface supercells ($\sim 5\times5\times41$\,nm$^3$, 112,800--178,080 atoms) pairing 15 metals with diamond(100), (110), and (111). After equilibration at 300\,K and zero triaxial pressure, we ran three independent trajectories per interface, each consisting of 0.2\,ns thermalization at 300\,K, 1\,ns preheating, and 5\,ns production NEMD. The interfacial lattice thermal conductance was calculated as
\begin{equation}
    G=\frac{|J|}{|\Delta T|},
    \label{eq:conductance}
\end{equation}
where $J$ is the steady-state heat flux normal to the interface, averaged over the final 4\,ns. On each side, we fitted a straight line to the temperature profile 4--12\,nm from the interface. We extrapolated both fits to the interface and took the difference between the extrapolated temperatures as $\Delta T$ (Supplementary Fig.~\suppfig{diamond-diagnostics}{40}). We also computed interfacial spectral heat currents~\cite{Fan2019HNEMD}.

Bulk metal phonon cutoffs $\nu_{\max}$ were obtained with Phonopy~\cite{Togo2023Phonopy}, and interfacial stiffnesses ($K_\perp, K_\parallel$) were extracted from $\pm 0.025$\,\AA{} rigid slab displacements. The coefficients ($\tilde{c}_1=0.045$, $\tilde{c}_2=3.64$) in Eq.~\eqref{eq:diamond-scaling} were fitted by ordinary least squares in SI units and refitted in each leave-one-metal-out and leave-one-facet-out fold (\href{supp.pdf\#note:diamond-scaling}{Supplementary Note~7} and \href{supp.pdf\#tab:diamond-scaling-ablation}{Supplementary Table~S8}). For Pareto screening (\autoref{fig:diamond-itc}g), the rigid cleavage work $W_{\mathrm{ad}}=\langle(E_{\mathrm{C}}+E_{\mathrm{M}}-E_{\mathrm{CM}})/A\rangle$ was computed directly with frozen EqV3-MPtrj across three 300\,K, zero-normal-pressure interface snapshots of area $A$, keeping the isolated diamond ($E_{\mathrm{C}}$) and metal ($E_{\mathrm{M}}$) slabs at their joined coordinates.

\backmatterheading{Use of generative AI tools}
\noindent Generative AI tools were used to assist with language editing and manuscript restructuring. All scientific claims, numerical results, analyses, and interpretations were reviewed by the authors, who take responsibility for the final manuscript.

\backmatterheading{Data availability}
\noindent The training sets and distilled potentials for the 16-metal and metal--diamond benchmarks, together with the interface data, will be available on Zenodo upon publication. The original UNEP-v1 dataset~\cite{Fan2024UNEPdataset} is available at \mbox{\urlstyle{same}\small\url{https://doi.org/10.5281/zenodo.11533864}}.

\backmatterheading{Code availability}
\noindent The FMKD web platform for distilling EqV3-MPtrj predictions into task-specific NEP4 potentials is publicly available at \mbox{\urlstyle{same}\url{https://fmkd.net/}}.
We will release FMKD examples on GitHub and Zenodo upon publication. {\urlstyle{same}\def\UrlBreaks{\do\/}\def\UrlBigBreaks{\do\/}\Urlmuskip=0mu\rightskip=0pt plus 1em\hyphenpenalty=10000\exhyphenpenalty=10000 Source code is available for TorchNEP~\cite{wu2026torchnep} (\url{https://github.com/mushroomfire/torchnep}), \GPUMD{}~\cite{Xu2025-GPUMD} (\url{https://github.com/brucefan1983/GPUMD}), DeePMD-kit~\cite{Zeng2025DeePMDkit} (\url{https://github.com/deepmodeling/deepmd-kit}), pacemaker~\cite{Bochkarev2022Pacemaker} (\url{https://github.com/ICAMS/python-ace}), LAMMPS~\cite{LAMMPS} (\url{https://github.com/lammps/lammps}), Phonopy~\cite{Togo2023Phonopy} (\url{https://github.com/phonopy/phonopy}), Calorine~\cite{Lindgren2024Calorine} (\url{https://gitlab.com/materials-modeling/calorine}) and GPUMDkit~\cite{Yan2026GPUMDkit} (\url{https://github.com/zhyan0603/GPUMDkit}). Wisevolve distributes binaries for WPT~\cite{Bu2026WPT} (\url{https://github.com/Wisevolve/Wisevolve-Potential-Trainer/releases}) and WPE~\cite{Bu2026WPE} (\url{https://github.com/Wisevolve/Wisevolve-Potential-Engine/releases}).\par}

\backmatterheading{Author contributions}
\noindent F.Y.Z., W.Q., S.Y., and P.Y. conceived and designed the study. F.Y.Z. and W.Q. developed the foundation-model knowledge distillation workflows, performed the cross-architecture throughput benchmarks and multi-teacher ablations, and coordinated the cross-domain validations. F.Y.Z. executed the high-throughput metal--diamond interfacial thermal transport simulations and developed the physical scaling model. Z.Y., Z.Z., W.J., D.L., Y.B., X.Z., J.G., Y.H., H.B., B.Z., F.P., Z.L., F.N.Z., S.D., P.Z., X.W., Z.W., Z.Q., K.Z., Z.P.F., Y.P.L., W.Y., Y.C., F.S., J.L., S.L., Y.Z., W.O., S.O., and Y.N. contributed reference datasets, domain-specific atomistic simulations, and physical analyses across metallic, disordered, low-dimensional, porous, nuclear-fuel, ionic, ferroelectric, nanofluidic, and reactive systems. Z.Y.F., Y.L.L., S.Y., and P.Y. supervised the project. F.Y.Z. and P.Y. wrote the original manuscript, and all authors discussed the results and reviewed and edited the manuscript.

\backmatterheading{Competing interests}
\noindent H.B. and Z.Y.F. are affiliated with Wisevolve, which develops the WPT and WPE software used in this work. The remaining authors declare no financial or non-financial competing interests.

\backmatterheading{Acknowledgements}
\noindent The authors acknowledge financial support from the National Key Research and Development Program (2024YFA1209801), the National Natural Science Foundation of China (Grant Nos. 12602174, 12674045, GYKP022, 225B2917, and 22509162), and the Xi'an Jiaotong University Young Talent Program (LX6J0240001). The authors also acknowledge the Open Source Supercomputing Center of S-A-I for providing computing resources.

\backmatterheading{Correspondence}
\noindent Correspondence and requests for materials should be addressed to Zheyong Fan, Yilun Liu, Shengying Yue, and Penghua Ying.

\backmatterheading{References}
\def\UrlBreaks{\do\/\do\-}
\def\UrlBigBreaks{\do\/}
\bibliographystyle{naturemag}
\bibliography{ref}

\end{document}